\documentclass[twocolumn]{aastex701}
\usepackage{natbib}
\usepackage{gensymb}
\usepackage{graphicx}
\usepackage[T1]{fontenc}

\begin{document}
\nolinenumbers

\title{What is Lava World LHS 3844 b's surface made of?}

\author[orcid=0009-0006-7156-3152, sname='Bohl']{Abigail Bohl}
\affiliation{Carl Sagan Institute, Ithaca NY, 14853, United States}
\affiliation{Cornell University, Department of Astronomy, Ithaca NY, 14853, United States}
\email{acb338@cornell.edu}  

\author[orcid=0000-0002-9995-7552, sname='Biren']{Jonas Biren} 
\affiliation{Carl Sagan Institute, Ithaca NY, 14853, United States}
\affiliation{Cornell University, Department of Astronomy, Ithaca NY, 14853, United States}
\email{jab863@cornell.edu}  

\author[orcid=0000-0002-0436-1802, sname=Kaltenegger]{Lisa Kaltenegger}
\affiliation{Carl Sagan Institute, Ithaca NY, 14853, United States}
\affiliation{Cornell University, Department of Astronomy, Ithaca NY, 14853, United States}
\email{lk433@cornell.edu}

\begin{abstract}
With the first hot, rocky lava worlds observed by the James Webb Space Telescope (JWST), investigating whether these worlds resemble our Solar System becomes tangible.
In particular, JWST thermal emission spectra of the ultrashort-period super-Earth LHS~3844~b are beginning to provide insight into its surface composition. 
While a wide range of materials have been proposed for exoplanet compositions, very limited high-temperature laboratory data exist on their radiative properties. 
However, the two databases, which together include ten diverse compositions at high temperatures (1000--1800 K), have not yet been applied to LHS 3844~b. 
%
Here we fit JWST/MIRI observations of LHS~3844~b with emission spectra of ten high-temperature natural and synthetic materials. 
For the two available JWST datasets, we find that one is best fit by basaltic compositions and the other by trachyandesite for the ten high-temperature materials tested. 
Basalt is the most common composition in our Solar System, and trachyandestic volcanism has been proposed for the early Solar System, making both compositions physically reasonable surface materials for lava worlds. 
Our analysis shows that high-temperature emissivity data are a key input to lava world models and can inform how future observations can break the degeneracy between surface materials for these planets. 
We show how future JWST observations between 10.5 and 12~$\mu$m can further constrain the surface composition of LHS~3844~b. Additional measurements around 18~$\mu$m can also break the degeneracy between some of the surface materials tested.

\end{abstract}


\section{Introduction}
Probing the composition of ultra-short-period (USP) rocky exoplanets is critical to understanding whether rocky exoplanets are similar to Solar System planets. 
Several of these planets have already been observed with the James Webb Space Telescope (JWST) \citep[e.g.,][]{Vanderspek2019, Kreidberg2019, Lyu2024, Hu2024, Zieba2026, Paragas2026}. 
Surveys suggest that many of these close-in rocky `lava worlds' \citep[for reviews on lava worlds see e.g.,][]{Chao2021, LichtenbergandYamila2025} have little or no atmosphere \citep{Crossfield2022, Greene2023, Zieba2023, WeinerMansfield2024, Xue2024, Xue2025, Zhang2024, Allen2025, Fortune2025, Luque2025, MeierValdes2025, Wachiraphan2025, Connors2026, Gillon2026, Holmberg2026, Rochon2026}, allowing us to directly observe their surfaces, providing insight into the geological history of rocky worlds outside our solar system. 
Distinctive features of surface materials in the near- and mid-infrared (MIR) allow us to probe their compositions \citep[e.g.,][]{MiguelKaltenegger2011, hu2012, Whittaker2022, Fortin2022, Fortin2024, Guimond2024, Paragas2025, Hammond2025}.

Arguably, these planets may also serve as a window into the composition of other rocky planets in the same system \citep[e.g.,][]{Miguel2010}, and thus provide important context for habitability \citep[e.g.,][]{Kaltenegger2017}.

However, as many studies have noted (see above), it is critical that laboratory emission measurements are taken at temperatures similar to those of a planet's surface. 
Extrapolating low-temperature measurements for these highly irradiated surfaces risks misidentifying their compositions, because emissivity varies strongly with temperature \citep[e.g.,][]{Biren2022, Li2022, Thompson2021, ferrari2020}, 

%

LHS~3844~b is a hot, rocky USP super-Earth (1.303 $\pm$ 0.022~ $R_{\oplus}$, $2.27\pm0.23$ $M_{\oplus}$ \citep{Vanderspek2019, Hacker2026, Nagel2026, Paragas2026}, with an average density consistent with an Earth-like bulk composition and a very thin or no atmosphere. 
Space-based IR Spitzer and ground-based transmission observations suggest atmospheric pressures below 0.1 bar, with JWST observations suggesting even lower pressures below 100~mbar and 10~$\mu$bar for atmospheres containing $\mathrm{CO_2}$ and $\mathrm{SO_2}$, respectively \citep{Kreidberg2019, Diamond-Lowe2020, Zieba2026}. 
These atmospheric constraints indicate that surface features should dominate LHS~3844~b's thermal emission spectrum, making it a prime target for exploring its surface composition with JWST. 
It orbits a nearby mid-M dwarf host star, LHS 3844 ($R_*$=0.189 $\pm$ 0.006~$R_\odot$, $T_*=3080 \pm 50$~K, $\log(g)=5.07 \pm 0.04$ every 11.1 hours, producing a maximum predicted dayside temperature of 1045~K at the substellar point for the zero-albedo case. 

When identifying the composition of lava worlds, a common limitation is that available laboratory emissivity data does not extend to the equilibrium or dayside temperatures of these planets. Especially for lava worlds without substantial atmospheres, radiative heat loss is a dominant component of the surface energy balance, and thus the emissivity of a material is critical for deriving surface temperatures and modeling thermal behavior \citep[e.g.][]{Salisbury1997, Hapke2012} -- and for identifying what the surfaces of lava worlds are made of. 

%
Previous studies of the surface of LHS~3844~b with JWST/MIRI have converted laboratory reflectance spectra measured at temperatures below the $\sim$1000~K dayside into emissivity spectra: 
\citet{Zieba2026} used hemispherical reflectance spectra \citep{Paragas2025}, as well as bidirectional reflectance spectra from the RELAB Spectral Database \citep{Milliken2021, hu2012}, and found the surface best matched by a blackbody (BB) or dark, low-silica materials such as basalt or other olivine-rich materials. \citet{Paragas2026} also used RELAB spectra to fit a tentative feature between 10 and 12~$\mu$m with fayalite (the iron end-member of olivine), and discussed that it might also be consistent with spinel or silicon carbide. They noted that high-temperature laboratory measurements should be used to further constrain the composition of the planet's surface \citep{Paragas2026}.

High-temperature emissivity measurements are critical for interpreting the thermal emission spectra of lava worlds; however, there is limited high-temperature laboratory emission data available. One of the two high-temperature databases (Bir22) \citep{Biren2022} focuses on the reflectance and emissivity of natural compositions between 600~K and 1800~K, the other one (For24) focuses on the reflectance and emissivity of synthetic compositions between 1175~K to 1620~K (800 to 1350 C) \citep{Fortin2024}, based on compositions predicted to be common on rocky exoplanets \citep{Putirka2019, Putirka2021}. 
%
%

We use these high-temperature laboratory emission data for a total of ten different materials to simulate the emission spectra of LHS~3844~b between 5 and 25~$\mu$m and test whether they fit the published JWST measurements. 
%
We show that high-temperature laboratory emission spectra of rocks provide key information for interpreting the composition of lava worlds, and that models using them can identify which additional observations are needed to break degeneracies between compositions.

\section{Methods}

\begin{figure}
    \centering
    \includegraphics[width=\linewidth]{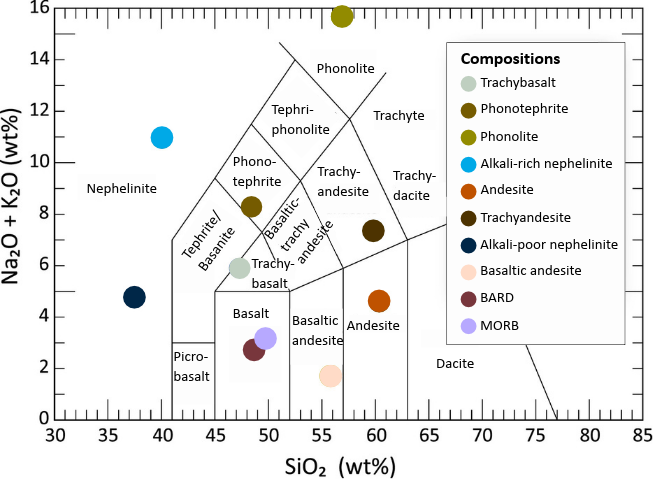}
    \caption{Compositions of the ten high-temperature materials with laboratory emission data used in our analysis \citep{Fortin2024,Biren2022}.}
    \label{fig:MarkComposition}
\end{figure}

The high-temperature laboratory emission databases provide two basaltic compositions (Bir22: MORB, BARD: 600--1800~K) \citep[see details in][]{Biren2022} and eight highly diverse potential exoplanet surface compositions (For24: 1175~K--1620~K) \citep[see details in][]{Fortin2024}, for a total of ten possible exoplanet surfaces (see Fig. \ref{fig:MarkComposition}). The eight synthetic surface compositions cover a wide range of expected exoplanet compositions \citep[e.g., including high Fe and Si mantle contents based on models by][]{Putirka2019}: an alkali-rich (14684-30) and an alkali-poor nephelinite (81262-30), a phono-tephrite (6856-30), a phonolite (6856-50), a basaltic andesite (MM3-10), a trachy-basalt (6856-10), a trachy-andesite (59639-30), and an andesite (22907-30) with melt fractions of F = 10\%, 30\%, or 50\% as denoted in brackets next to their code names. 
These high-temperature laboratory emission data correspond to materials expected on partially molten lava-world surfaces. 

To model the eclipse depth for different surface compositions, we divided the modeled planetary emission spectrum by the stellar spectrum. We used the averaged, flux-calibrated stellar spectrum in the available wavelengths (5.0939~$\mu$m–12.5468~$\mu$m) \citep{Paragas2025} and extend it above 12~$\mu$m using the version 4 cloud-free SPHINX spectral grid\footnote{https://zenodo.org/records/11392341} \citep{iyer2023}, which is parametrized by stellar effective temperature, surface gravity, metallicity, and carbon-to-oxygen ratio. We linearly interpolated surrounding grid spectra for each parameter to the target parameters. We used a stellar effective temperature of $\mathrm{T_{eff}=3080\pm50~K}$, surface gravity log($g$)$= 5.07 \pm 0.04$, metallicity $\mathrm{[Fe/H]=0.22\pm0.10~dex}$ and a solar carbon-to-oxygen ratio (C/O = 0.51 \citep[see][]{Bergemann2021, Zieba2026}). 
%
We calculated the maximum dayside temperature assuming zero albedo as $\mathrm{T_{day} = T_* \sqrt{R_*/a} \times (2/3)^{1/4}}$ \citep{Cowan2011}. 

We model the thermally emitted planetary flux from each planet, assuming that the planetary surface is entirely composed of each composition at a given temperature \citep[following][]{first2025, Zieba2026, Paragas2026}. We generate hot planet surface emission model spectra between $\sim$ 800—1400~K, focussing on a temperature range around LHS~3844~b's dayside temperature. We interpolated our full grid from both databases with monotonic cubic splines to 1~K resolution. We extended one of the two laboratory datasets (For24) down to 800~K for our modeling grid, assuming the same spectrum between 1073.15~K and 800~K, because its lowest measurement is at 1073~K, slightly above the predicted dayside temperature for LHS~3844~b. 

We modeled the planet-to-star flux ratio $F_p/F_*$ as

\begin{equation}\label{eq:emisison}
    \frac{F_p}{F_\star} = \left(\frac{R_p}{R_*}\right)^2 \frac{B_{\lambda, T}}{I_{\lambda, \star}} \epsilon_\lambda ,_T 
\end{equation}
where $R_p$ is the planetary radius, $R_*$ is the stellar radius, $B_{\lambda, T}$ is the BB radiance function dependent on wavelength $\lambda$ and temperature $T$, $I_\lambda$ is the stellar radiance, and $\epsilon_{\lambda,T}$ is the spectral emissivity. We also generate BB emission spectra for each planet using Equation \ref{eq:emisison} with a constant emissivity of $\epsilon_\lambda$=1. 

For each composition, we fit the modeled eclipse depth to the published MIRI observations of LHS~3844~b. 
We used a two-parameter model where surface temperature and $R_p/R_*$ may vary, and placed a uniform prior of $\mathcal{U}(900, 1200)$ K on the temperature and a Gaussian prior of $\mathcal{N}(0.6262, 0.00073)$ on $R_p/R_*$ \citep[following][]{Paragas2026}. 

\section{Results}

\begin{figure}
    \centering
    \includegraphics[width=\linewidth]{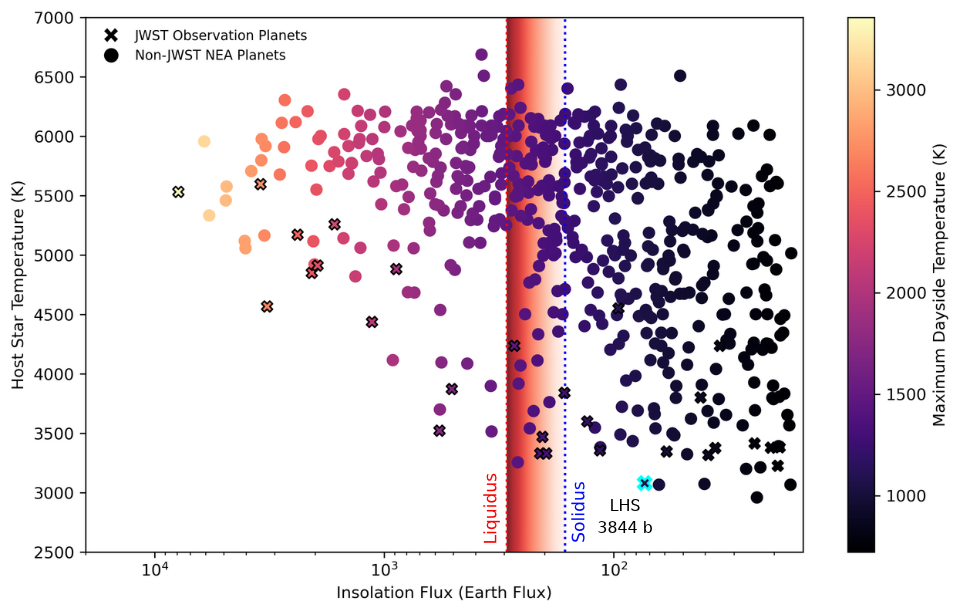}
    \includegraphics[width=\linewidth]{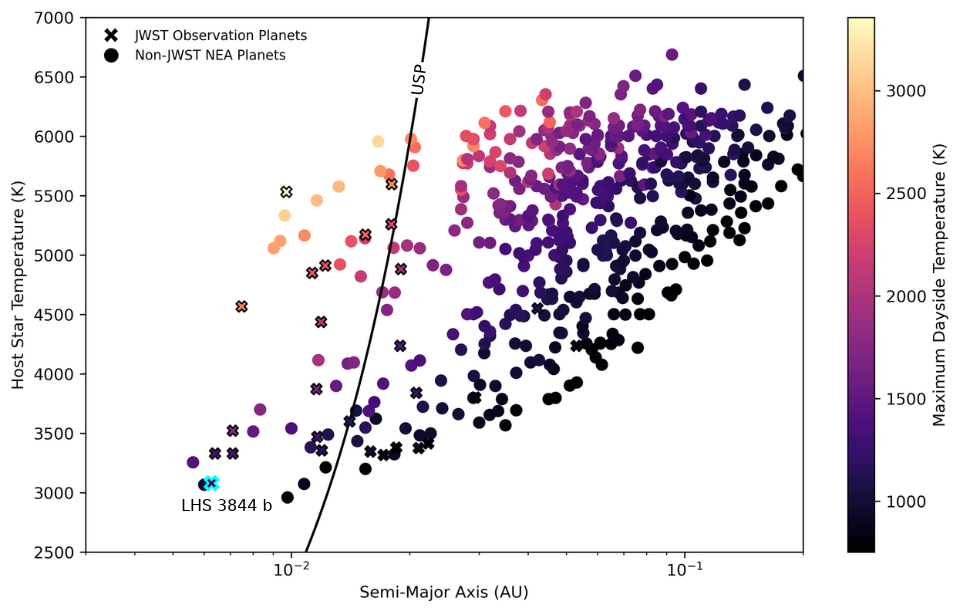}
    \caption{Comparison of LHS 3844 b with other USP planets: host star temperature versus (top) insolation flux, and (bottom) semi-major axis (approximate maximum dayside temperature where basalt is expected to start to melt (between $\sim$ 1275~K (solidus) and $\sim$ 1475~K (liquidus) at 1atm indicated for reference.}
    \label{fig:fluxvstemp}
\end{figure}

We use high-temperature laboratory data to explore the composition of LHS~3844~b, a lava-super-Earth consistent with an Earth-like bulk composition and likely no substantial atmosphere. Figure \ref{fig:fluxvstemp} compares LHS~3844~b with other USP planets with radii $\leq$ 2 Earth radii and maximum dayside temperatures above 700~K, showing their host star temperature vs. insolation flux (top) and vs. semi-major axis (bottom). 

Figure \ref{fig:fluxvstemp} shows that LHS~3844~b orbits very close to its host star and its maximum dayside temperature is just below the temperature region where basalt is expected to melt (on Earth's surface that is roughly between $\sim$1275~K to $\sim$1475~K at 1~atm), as indicated by the simplified solidus and liquidus dotted lines plotted for reference, though specific temperatures depend on the specific composition, volatile content, and pressure.


\begin{figure}
    \centering
    \includegraphics[width=0.8\linewidth]{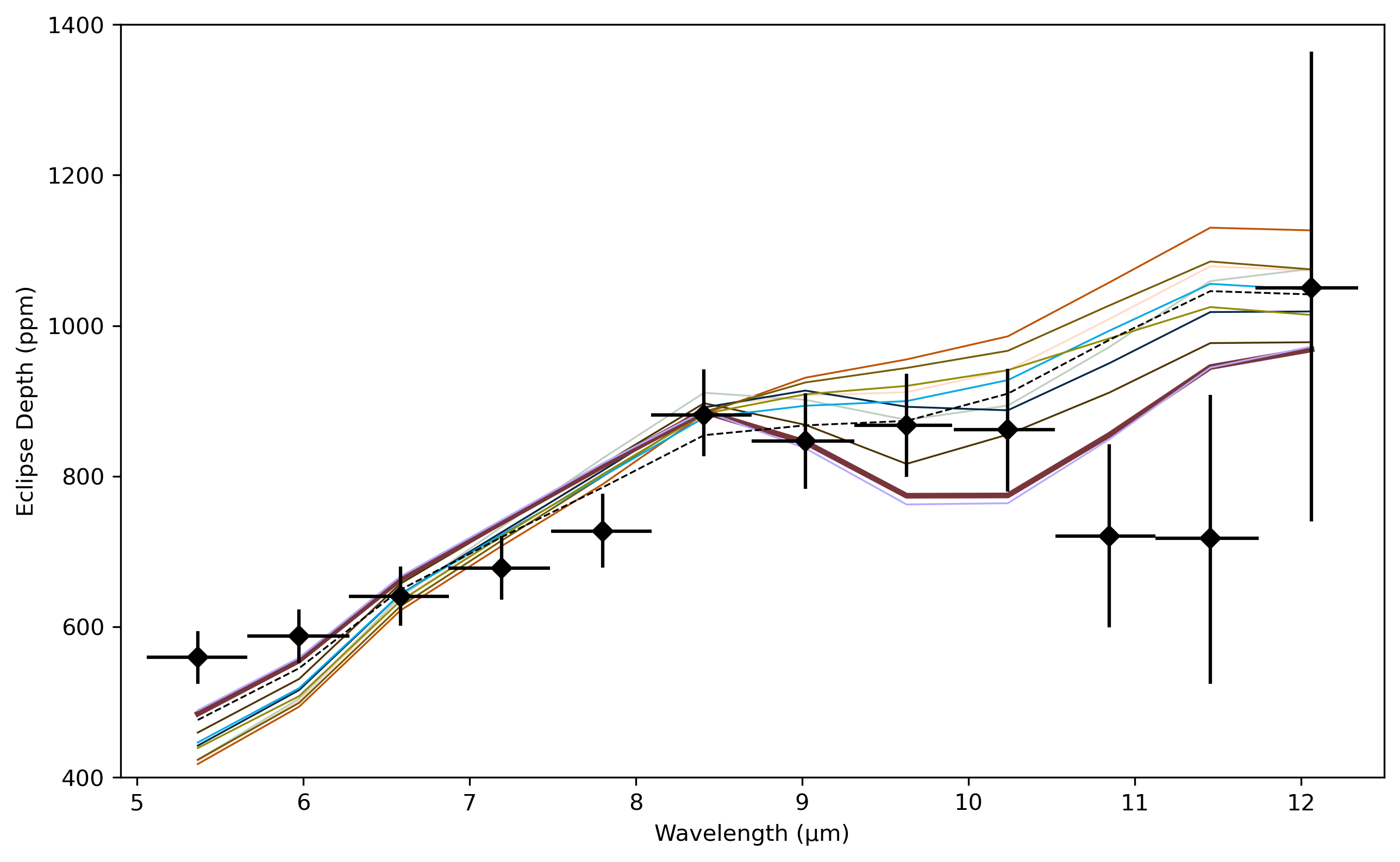}   
    \includegraphics[width=0.8\linewidth]{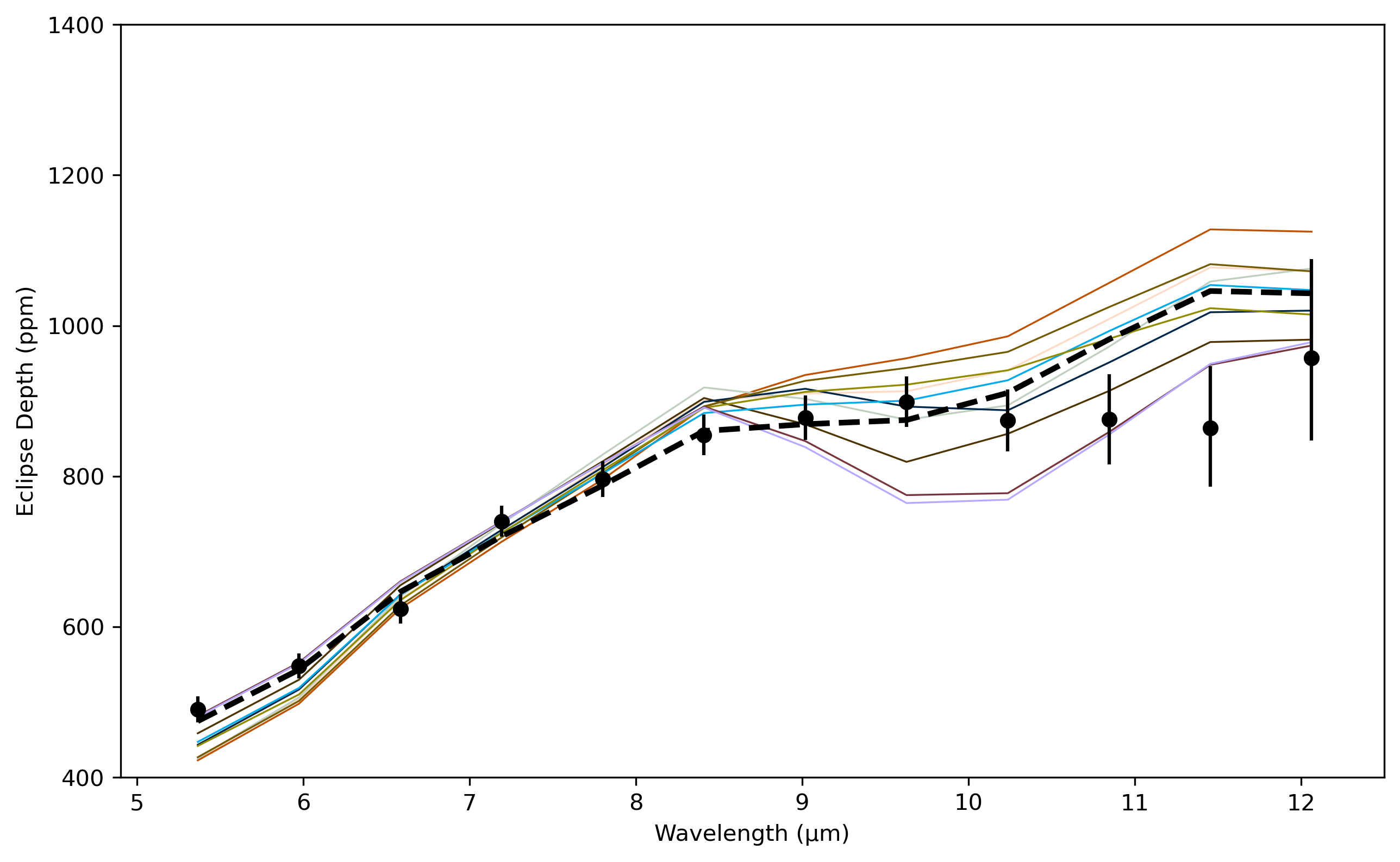}
    \includegraphics[width=0.8\linewidth]{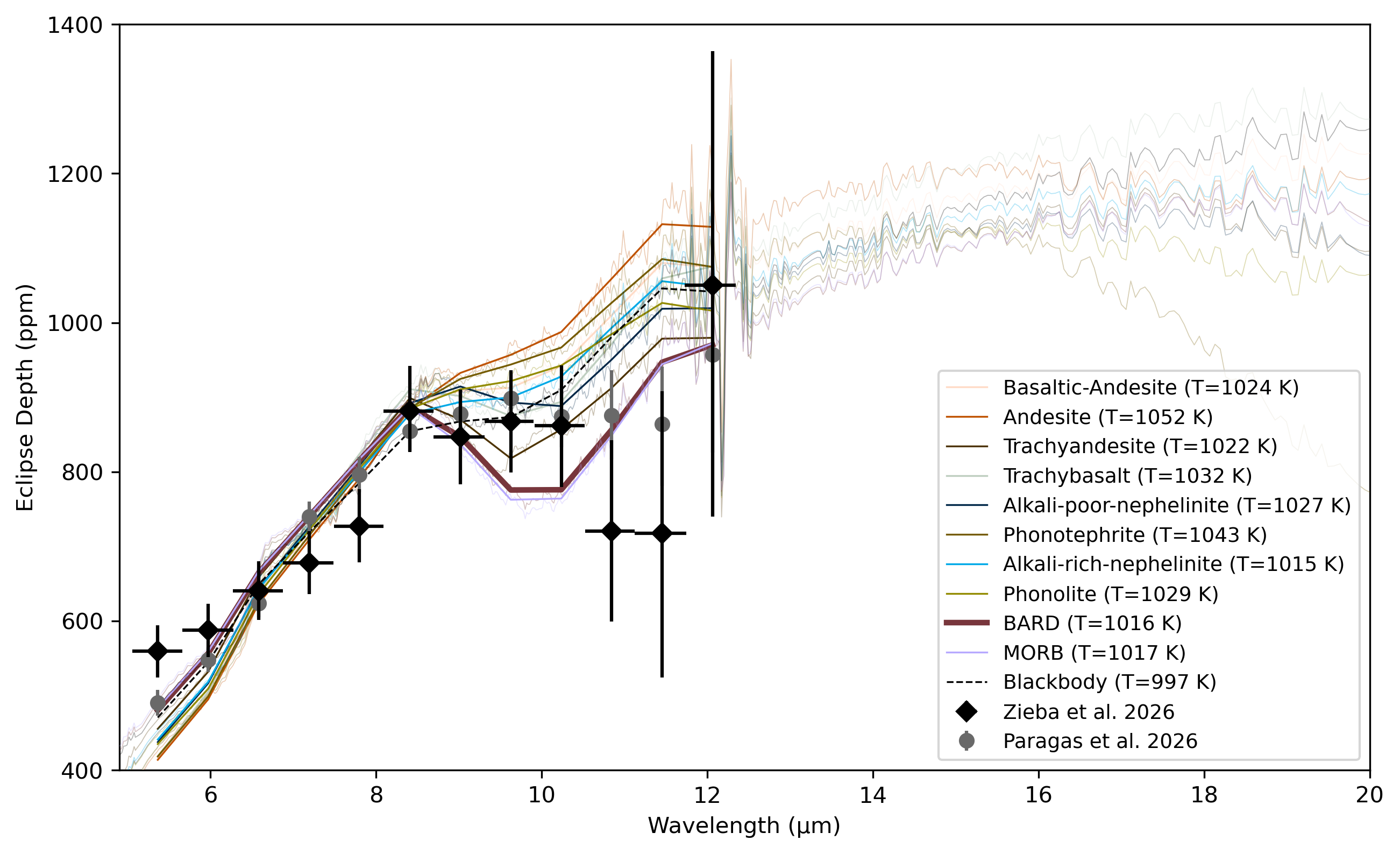}
        \caption{LHS 3844 b models and (top) MIRI eclipse depth for two JWST datasets: (top) Dataset 1 \citep{Zieba2026}, (bottom) Dataset 2 \citep{Paragas2026}. For both datasets, we show the best model fits to the dataset for the ten high-temperature materials considered in this study.}
    \label{fig:spectraLHS}
\end{figure}



Table~\ref{tab:best-fits} lists the corresponding temperatures and goodness-of-fit values for hot-surface models without atmospheres for both datasets. Figure \ref{fig:spectraLHS} shows the best-fit temperature for each composition, with the overall best-fit highlighted in bold. Figure \ref{fig:spectraLHS} shows that measurements at longer wavelengths, e.g., around 18~$\mu$m, could break the degeneracy between some of the surface materials tested. 

Our BB-only fit for both datasets $\mathrm{T = 997 \pm 11}~K$ agrees well with previous analysis (T = 997 ${\pm 11}$~K \citep{Paragas2026}, T = 1000 {$\pm 14$}~K \citep{Zieba2026}). 
For dataset 1 \citep{Zieba2026} the best fits are the two high-temperature basalts of 1015~K and 1017~K (reduced $\chi^2$ \textless 2), followed by a BB of 996~K. 
For dataset 2 \citep{Paragas2026} trachyandesite at 1021~K is the best-fitting composition of the ten compositions tested, with a BB at 997~K being the best fit to the data (reduced $\chi^2$ \textless 2). 

Both best fits to dataset 1 and dataset 2, basalt and trachyandesite, respectively, are compositions that could arguably make up the surface of lava worlds. Basalt is the most common material for bodies in our Solar System and is assumed to be common for exoplanets as well. Although trachyandesite is an evolved volcanic composition commonly found on Earth, the occurrence of volcanic materials of comparable composition in extraterrestrial samples shows that such magmas were also produced on other rocky bodies early in the Solar System's history \citep{Bischoff2014}. 
Thus, identifying trachyandesite would suggest that the surface may consist of evolved magmatic materials produced by differentiation during its geological evolution, rather than representing its initial melt composition.
%
%

To test whether reducing the higher uncertainty in the longer-wavelength JWST observations changes the best fit of the surface composition, we artificially reduced the uncertainty of the three data points between 10.5 and 12~$\mu$m to half, mimicking the effect of additional JWST observations (see Table~\ref{tab:best-fitshalf}). 
BARD and MORB remain the best fits for dataset 1, but trachyandesite and basalt (BARD) become a better fit than BB for the nominal data points between 10.5 and 12~$\mu$m with reduced uncertainty. This sensitivity analysis shows that further observations that reduce uncertainties between 10.5 and 12~$\mu$m are critical to identify the surface composition of LHS 3844 b. 

Although we cannot yet uniquely identify the composition of LHS~3844~b, our results show that, depending on the signal-to-noise ratio (SNR), different magmatic histories can produce compatible surface signatures for lava-world emission spectra. 
Our results show that further observations, especially reducing the uncertainties between 10.5 and 12~$\mu$m are critical for characterizing the surface composition of LHS 3844 b. 

\begin{deluxetable}{lccccc}
\tablewidth{0pt}
\tabletypesize{\footnotesize}
\tablecaption{Best fits to LHS 3844b JWST data for high-temperature surface composition \label{tab:best-fits}}
\tablehead{
\colhead{Composition} & \colhead{Data} & \colhead{$T_{\text{best}}$ (K)} & \colhead{$\chi^2$} & \colhead{logZ} & \colhead{$\chi^2_\nu$}
}
\startdata
\textbf{Dataset} \textbf{Ziebas} & \textbf{et al.} & \textbf{2026} \\
\hline
BARD & Bir22 & $1015 ^{+15}_{-14}$ & 16.56 & 92.91 & 1.66\\
MORB & Bir22 & $1017 ^{\pm 14}$ & 17.12 & 92.63 & 1.71\\
Blackbody & - & $997 ^{\pm 14}$ & 17.67 & 92.23 & 1.77\\
Trachyandesite & For24 & $1021 ^{+15}_{-14}$ & 21.04 & 90.62 & 2.10\\
Alkali-Poor N & For24 & $1026 ^{+15}_{-14}$ & 26.51 & 87.83 & 2.65\\
Alkali-Rich N & For24 & $1015 ^{\pm 15}$ & 26.99 & 87.54 & 2.70\\
Phonolite & For24 & $1028 ^{+16}_{-14}$ & 29.82 & 86.12 & 2.98\\
Trachybasalt & For24 & $1032 ^{\pm 15}$ & 34.49 & 83.80 & 3.45\\
Basaltic-Andesite & For24 & $1024 ^{\pm 15}$ & 36.62 & 82.65 & 3.66\\
Phonotephrite & For24 & $1043 ^{\pm 15}$ & 38.58 & 81.69 & 3.86\\
Andesite & For24 & $1051 ^{+16}_{-15}$ & 43.54 & 79.15 & 4.35\\
\hline
\textbf{Dataset} \textbf{Paragas} & \textbf{et al.} & \textbf{2026} \\
\hline
Blackbody & - & $997 ^{\pm 11}$ & 13.18 & 102.73 & 1.32 \\
Trachyandesite & For24 & $1021 ^{\pm 11}$ & 19.74 & 99.54 & 1.97 \\
Alkali-Poor N & For24 & $1032 ^{+12}_{-11}$ & 22.40 & 97.77 & 2.24 \\
Alkali-Rich N & For24 & $1021 ^{+12}_{-11}$ & 23.66 & 97.00 & 2.37 \\
Phonolite & For24 & $1038 ^{+11}_{-12}$ & 27.50 & 94.72 & 2.75 \\
BARD & Bir22 & $1009 ^{\pm 11}$ & 28.07 & 95.37 & 2.81 \\
MORB & Bir22 & $1003 ^{+13}_{-9}$ & 32.00 & 93.01 & 3.20 \\
Trachybasalt & For24 & $1041 ^{\pm 12}$ & 38.80 & 89.15 & 3.88 \\
Basaltic-Andesite & For24 & $1035 ^{+12}_{-11}$ & 41.89 & 87.22 & 4.19 \\
Phonotephrite & For24 & $1057 ^{+11}_{-12}$ & 47.86 & 83.79 & 4.79 \\
Andesite & For24 & $1068 ^{+17}_{-11}$ & 63.07 & 75.88 & 6.31 \\
\enddata
\tablecomments{
T best reports the best-fit temperature and one-sigma bounds.
log Z is the marginal likelihood.
$\chi^2_\nu$ is the reduced $\chi^2$, where $\chi^2_\nu = \chi^2/\nu$ with $\nu = n-m$. $n$ is the number of data points. $m$ is the number of free parameters. The table is sorted by $\chi^2$.}
\end{deluxetable}



%

\begin{deluxetable}{lccccc}
\tablewidth{0pt}
\tabletypesize{\footnotesize}
\tablecaption{Best fits to LHS 3844b JWST data with reduced uncertainties of the 3 data points between 10.5 and 12~$\mu$m. \label{tab:best-fitshalf}}
\tablehead{
\colhead{Composition} & \colhead{Data} & \colhead{$T_{\text{best}}$ (K)} & \colhead{$\chi^2$} & \colhead{logZ} & \colhead{$\chi^2_\nu$}
}
\startdata
\textbf{Scaled} & Zieba & \textbf{x0.5} \\
\hline
BARD & Bir22 & $1009 ^{+15}_{-13}$ & 24.13 & 91.15 & 2.41\\
MORB & Bir22 & $1013 ^{+16}_{-13}$ & 24.33 & 91.03 & 2.43\\
Trachyandesite & For24 & $1015 ^{+15}_{-14}$ & 32.97 & 86.56 & 3.30\\
Blackbody & - & $988 ^{\pm 14}$ & 37.96 & 83.91 & 3.80\\
Alkali-Poor N & For24 & $1018 ^{+15}_{-14}$ & 42.79 & 81.52 & 4.28\\
Alkali-Rich N & For24 & $1005 ^{+15}_{-14}$ & 48.74 & 78.43 & 4.87\\
Phonolite & For24 & $1019 ^{\pm 15}$ & 49.31 & 78.13 & 4.93\\
Trachybasalt & For24 & $1022 ^{\pm 15}$ & 54.34 & 75.62 & 5.43\\
Basaltic-Andesite & For24 & $1012 ^{+16}_{-14}$ & 61.18 & 72.13 & 6.12\\
Phonotephrite & For24 & $1031 ^{\pm 15}$ & 65.02 & 70.13 & 6.50\\
Andesite & For24 & $1037 ^{+15}_{-16}$ & 76.03 & 64.46 & 7.60\\
\hline
\textbf{Scaled} & Paragas & \textbf{x0.5}\\
\hline 
Trachyandesite & For24 & $1021 ^{+12}_{-11}$ & 25.93 & 98.31 & 2.59\\
BARD & Bir22 & $1008 ^{+11}_{-10}$ & 31.43 & 95.72 & 3.14\\
Blackbody & - & $998 ^{+12}_{-10}$ & 34.36 & 93.52 & 3.44\\
Alkali-Poor N & For24 & $1033 ^{+12}_{-11}$ & 34.86 & 92.76 & 3.49\\
MORB & Bir22 & $1003 ^{+14}_{-9}$ & 35.78 & 93.25 & 3.58\\
Phonolite & For24 & $1039 ^{\pm 12}$ & 44.16 & 87.27 & 4.42\\
Alkali-Rich N & For24 & $1023 ^{+12}_{-11}$ & 46.43 & 86.31 & 4.64\\
Trachybasalt & For24 & $1042 ^{+13}_{-11}$ & 59.95 & 79.28 & 6.00\\
Basaltic-Andesite & For24 & $1037 ^{\pm 12}$ & 70.40 & 72.98 & 7.04\\
Phonotephrite & For24 & $1059 ^{+10}_{-13}$ & 79.59 & 67.54 & 7.96\\
Andesite & For24 & $1085 ^{+3}_{-25}$ & 101.17 & 51.03 & 10.12\\
\enddata
\tablecomments{
T best reports the best-fit temperature and one-sigma bounds.
log Z is the marginal likelihood.
$\chi^2_\nu$ is the reduced $\chi^2$, where $\chi^2_\nu = \chi^2/\nu$ with $\nu = n-m$. $n$ is the number of data points. $m$ is the number of free parameters. The table is sorted by $\chi^2$.}
\end{deluxetable}


\section{Discussion} \label{sec:discussion}


The best fit to dataset 1 \citep{Zieba2026} using low-temperature materials was basalts or olivine-rich rocks, consistent with our best-fits to be hot-temperature basalts. 
The best fit to dataset 2 \citep{Paragas2026} using low-temperature materials was fayalite, the iron-rich end member of the olivine group, consisting of pellets pressed to resemble a solid slab (T=1020 ${\pm 11}$ K, $\chi^2$ = 3.6), however, the fayalite sample of loosely packed 0 – 30 grains was strongly disfavoured in their analysis ($\chi^2$ = 40.8). We do not have a fayalite sample in our high-temperature laboratory data and therefore cannot compare results for this material. These earlier results suggest that future high-temperature laboratory emission measurements of this specific composition could help characterize lava worlds.  
These results highlight the need to expand high-temperature experimental spectral libraries to encompass a wider diversity of magmatic compositions, which will be essential for interpreting current and future JWST observations and reducing compositional ambiguities in the characterization of rocky exoplanet surfaces.

Note that the JWST datasets have been co-added to improve SNR, which combines different visits and may also co-add potential variations in the planet's and in the host star's spectrum. While co-adding spectra between visits is necessary to improve SNR, it could affect the signal across part or all of the observed wavelength range. 
With further observations, observers can test the potential sensitivity of the results by co-adding different visits and comparing the co-added data (e.g., co-adding visits 1 to 3 vs visits 4 to 6). Additional detailed modeling of the host star can help identify variations during and between observations.

Here, following earlier studies, we modeled the planet as having a single surface composition and did not yet explore the possibility of mixed compositions or different thermal regions on the planet's surface. 
In addition, although models have constrained the thickness of specific atmospheric models, thin atmospheres could potentially also contribute to the emission spectra, modifying the observed features. 
Additional JWST observations can constrain data uncertainty, reduce ambiguity, and suggest specific compositions.

\section{Conclusion}
We explored the spectrum of LHS~3844~b, a lava world consistent with an airless rocky composition, using laboratory high-temperature emission data for ten materials. 
We found that the best fits are two high-temperature basalts of 1015~K and 1017~K, followed by a blackbody of 996~K for dataset 1 \citep{Zieba2026}, while the best-fit for the second dataset \citep{Paragas2026} is a blackbody of 997~K, followed by trachyandesite at 1021~K, for hot-surface models without atmospheres. 
Both basalts and trachyandesite are compositions that were suggested for a young Solar System and could arguably make up the surface of lava worlds.  

We show that reducing uncertainties between 10.5 and 12~$\mu$m is critical for characterizing the surface composition of LHS 3844 b: the best fit for dataset 2 changes from a blackbody to trachyandesite and basalt when the uncertainty on these three JWST data points is artificially reduced to half, mimicking additional JWST observations.
In addition, we show that observations around 18~$\mu$m could break the degeneracy for some of the surface materials tested. 

%
%

However, we could only compare the data with ten materials with published high-temperature laboratory emission data. 
These results highlight that we need to expand experimental spectral libraries to encompass a wider diversity of high-temperature magmatic compositions, which will be essential for interpreting current and future JWST observations and reducing compositional ambiguities in the characterization of rocky exoplanet surfaces.

In our search for planets like our own, investigating the composition of lava worlds allows us to compare them to Earth and other Solar System bodies to reveal similarities and differences between the compositions of planetary systems.
%
LHS~3844~b emission spectroscopy offers the first insights into its surface properties, hinting at either basaltic surface material or trachyandesite composition, both of which have been proposed as possibilities for early Solar System volcanism.

This analysis shows that emission spectroscopy of hot rocky exoplanets offers intriguing insights into their surface properties and the corresponding geological histories of lava worlds.

\begin{acknowledgments}

\end{acknowledgments}
AB, JB and LK acknowledge funding by NASA XRP 173938 Lava Worlds and the Carl Sagan Institute at Cornell for this research.
Special thanks to Aiden Zelakiewicz for discussions.

\bibliography{sample701}{}
\bibliographystyle{aasjournalv7}

\appendix

\begin{figure}
    \includegraphics[width=0.5\linewidth]{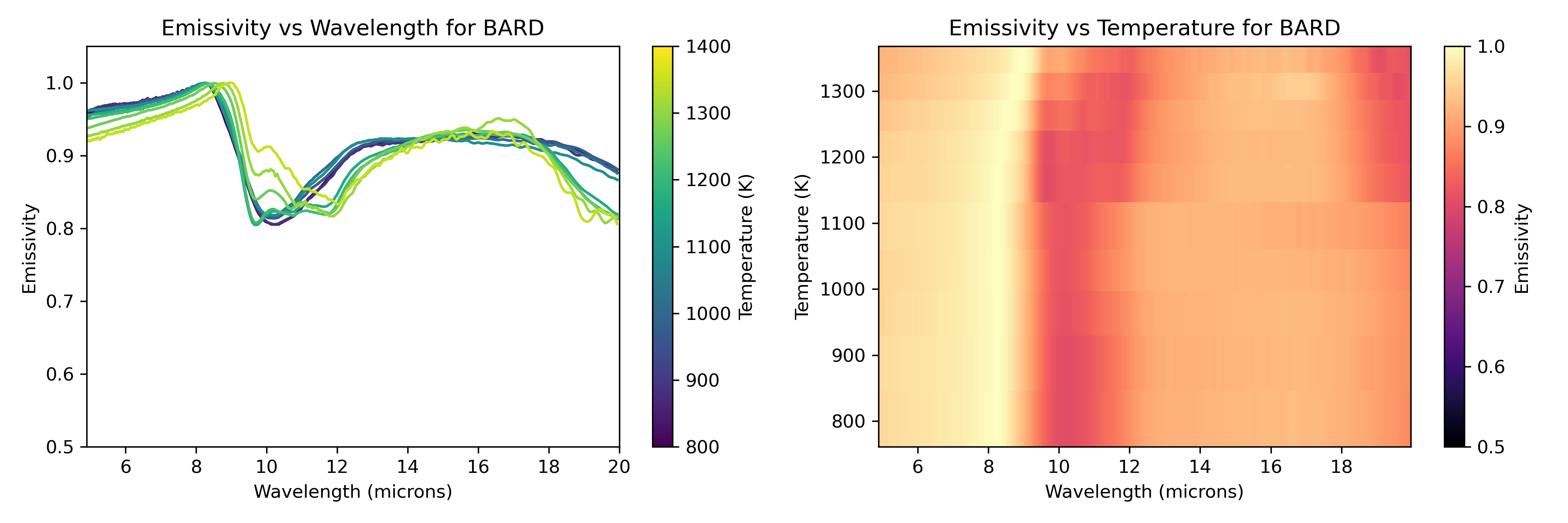}
    \includegraphics[width=0.5\linewidth]{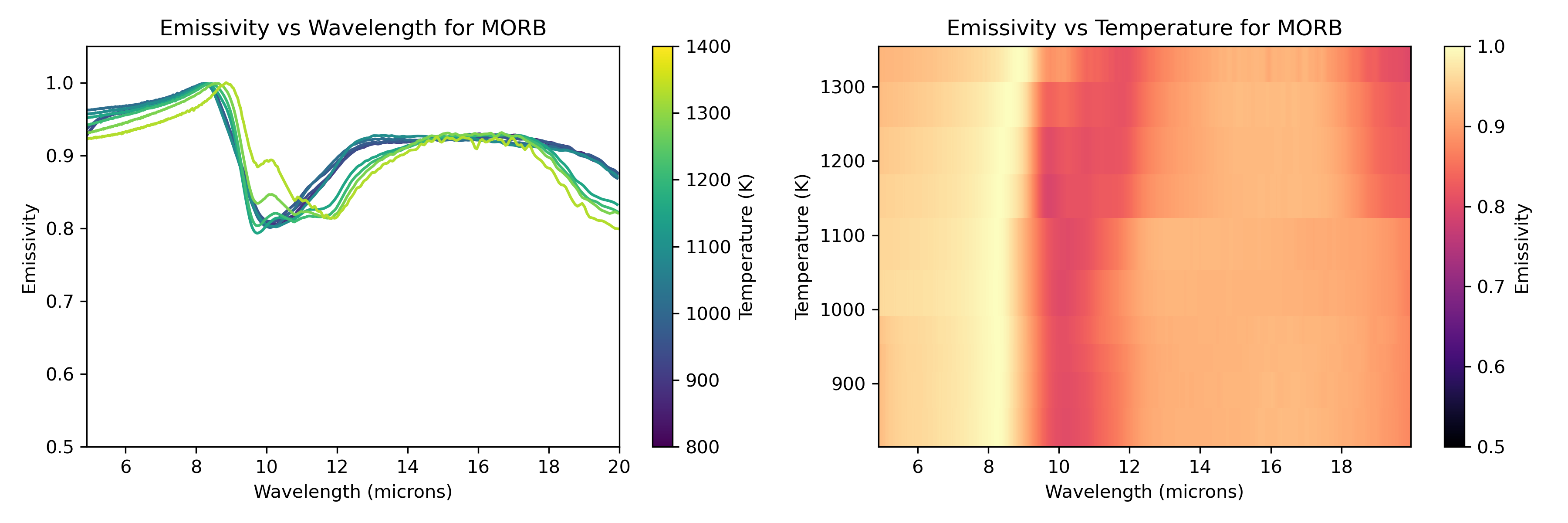}
    \includegraphics[width=0.5\linewidth]{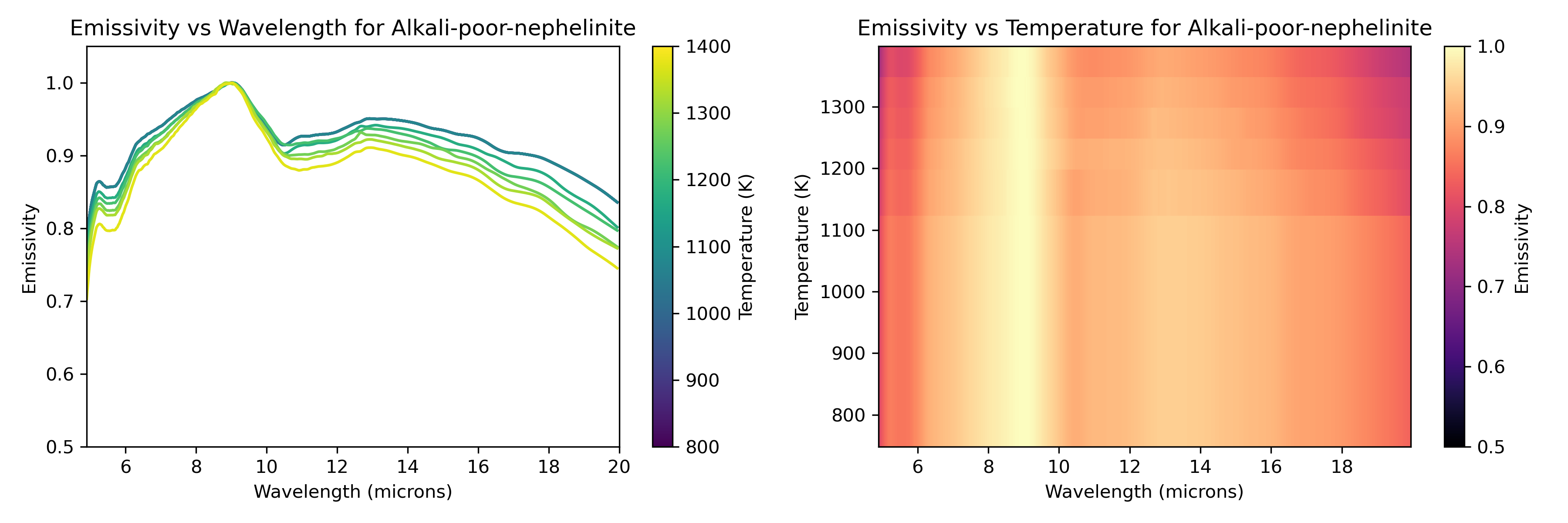}
    \includegraphics[width=0.5\linewidth]{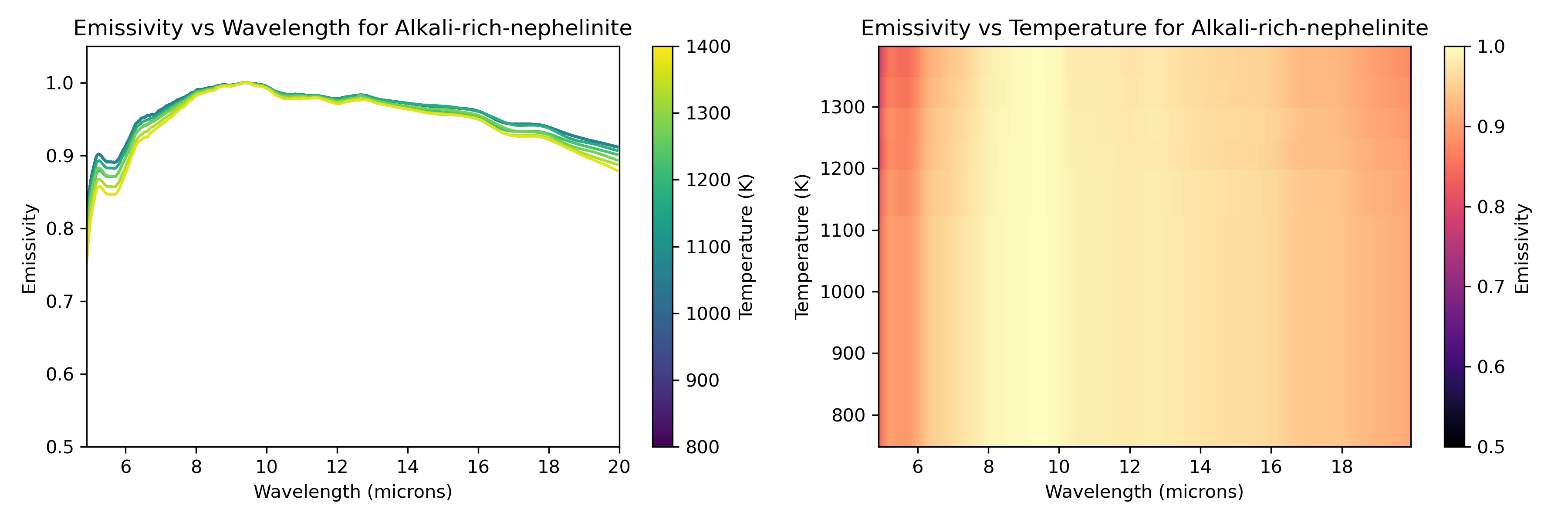}
    \includegraphics[width=0.5\linewidth]{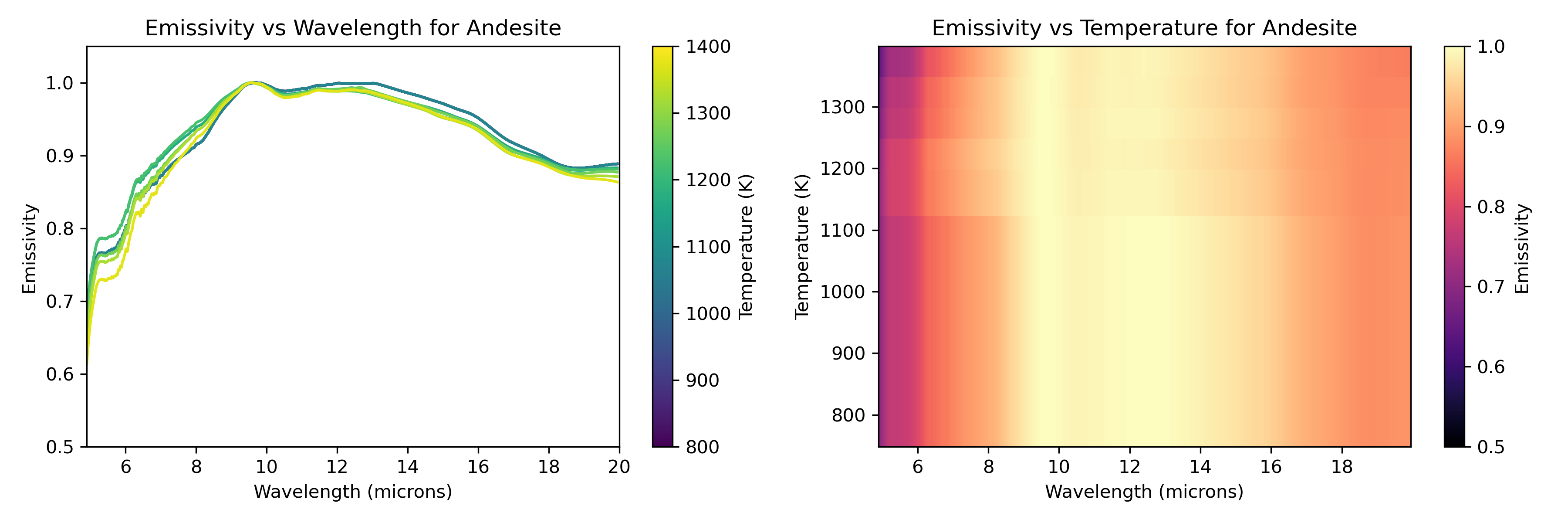}
    \includegraphics[width=0.5\linewidth]{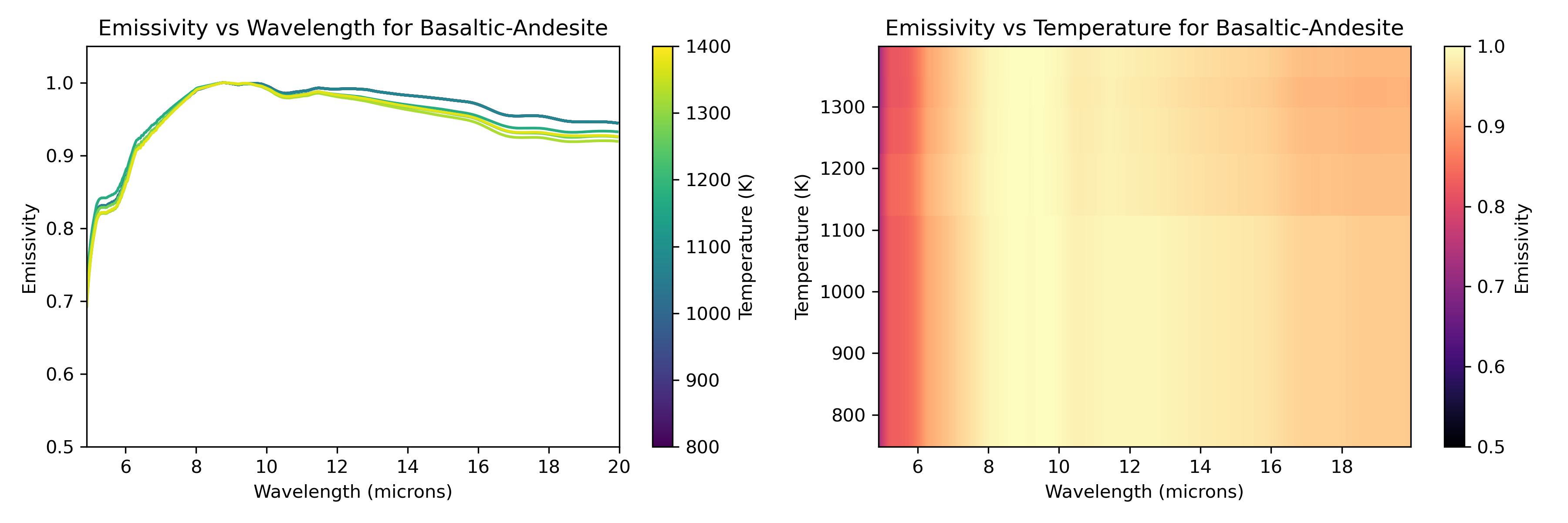}
    \includegraphics[width=0.5\linewidth]{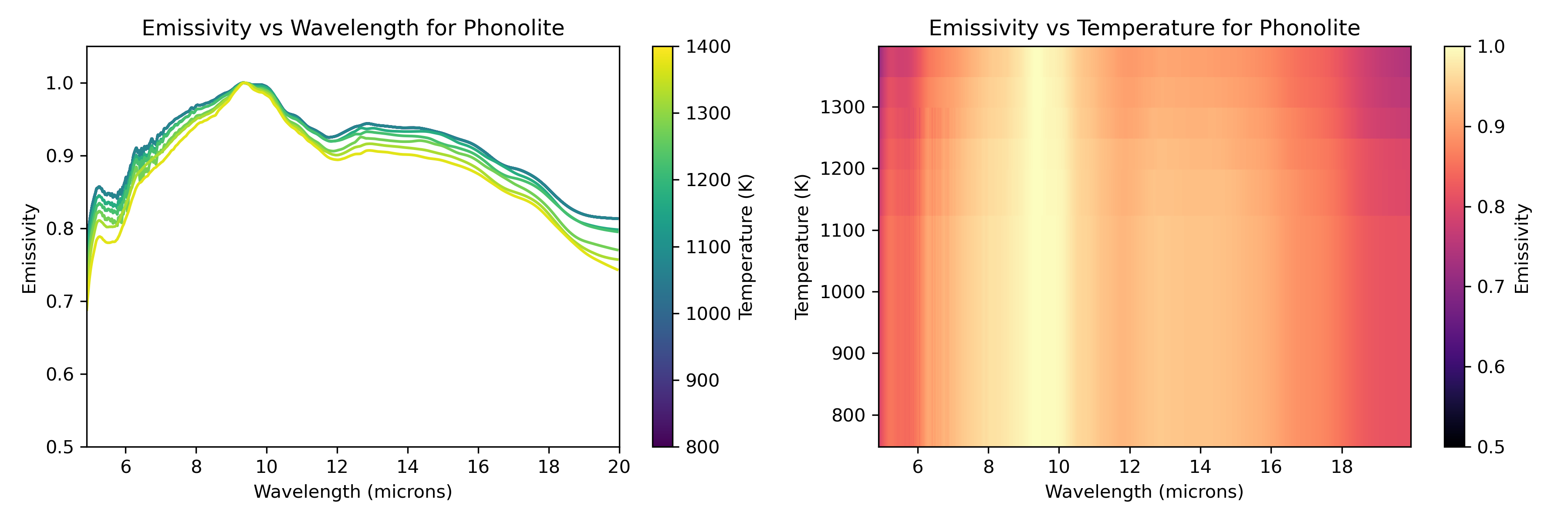}
    \includegraphics[width=0.5\linewidth]{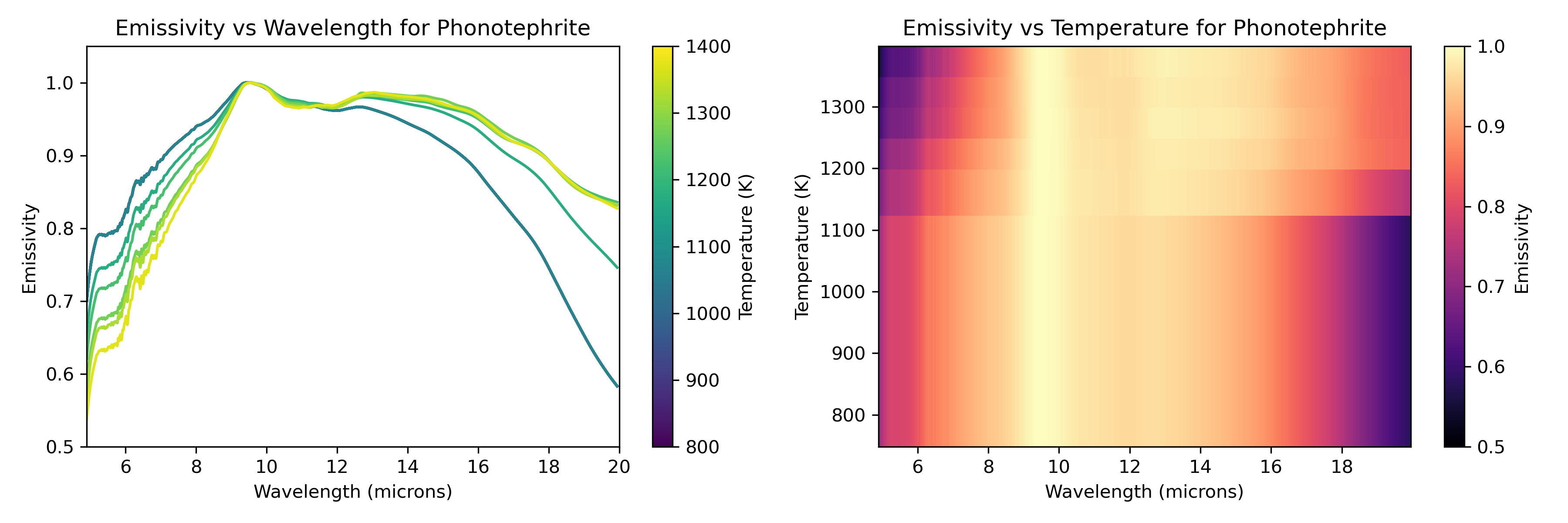}
    \includegraphics[width=0.5\linewidth]{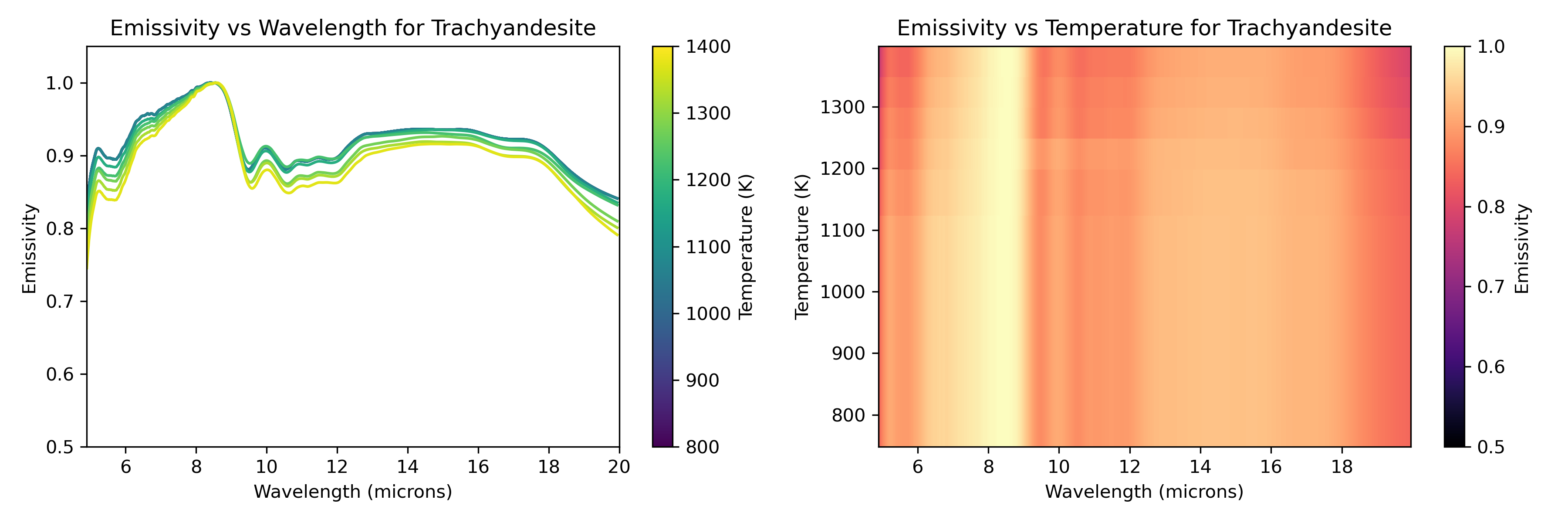}
    \includegraphics[width=0.5\linewidth]{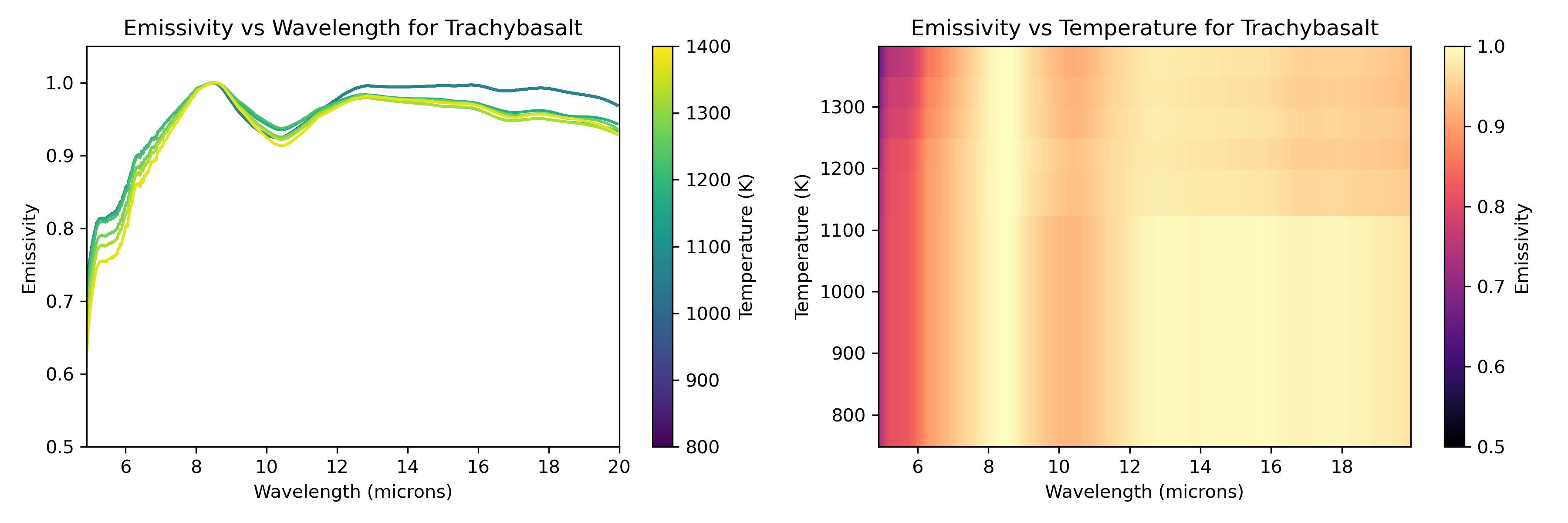}
    \caption{Emissivity versus temperature for the high-temeprature materials considered in our analysis \citep{Biren2022, Fortin2024}: Top (left) Bard, (right) Morb, 2nd row (left) Alkali-poor nephelinite, (right) Alkali-rich nephelinite, 3rd row (left) Andesite, (right) Basaltic-Andesite, 4th row (left) Phonolite, (right) Phonotephrite, bottom (left) Trachyandesite, (right) Trachybasalt}
    \label{fig:emiss-vs-temp}
\end{figure}

Figure \ref{fig:emiss-vs-temp} shows the emissivity versus temperature for the high-temeprature materials considered in our analysis \citep{Biren2022, Fortin2024}: Top (left) Bard, (right) Morb, 2nd row (left) Alkali-poor nephelinite, (right) Alkali-rich nephelinite, 3rd row (left) Andesite, (right) Basaltic-Andesite, 4th row (left) Phonolite, (right) Phonotephrite, bottom (left) Trachyandesite, (right) Trachybasalt

\end{document}